\documentclass{ws-ijmpe}
\def\wsdraftnote{}
\usepackage[super]{cite}
\usepackage{amsmath,amssymb}
\usepackage{xspace}
\usepackage{graphicx}
\usepackage{xcolor}
\usepackage[verbose,hypertexnames=false]{hyperref}
\hypersetup{colorlinks=false,allbordercolors=blue,pdfborderstyle={/S/U/W 1}}

\newcommand{\NAS}{NA61/SHINE\xspace}
\newcommand{\Ks}{\ensuremath{K^{0}_{\mathrm{S}}}\xspace}
\newcommand{\sNN}{\ensuremath{\sqrt{s_{\mathrm{NN}}}}\xspace}

\begin{document}
\setlength{\textfloatsep}{10pt plus 2pt minus 2pt}
\setlength{\floatsep}{10pt plus 2pt minus 2pt}
\setlength{\intextsep}{10pt plus 2pt minus 2pt}

\markboth{A. Tefelska for the NA61/SHINE Collaboration}{Charged and neutral kaons in Ar+Sc collisions}
\catchline{}{}{}{}{}

\title{Measurement of charged and neutral kaons in Ar+Sc collisions at the NA61/SHINE experiment}

\author{Angelika Tefelska for the NA61/SHINE Collaboration}

\address{Faculty of Physics, Warsaw University of Technology,\\
Koszykowa 75, 00-662 Warsaw, Poland\\
angelika.tefelska@pw.edu.pl}

\maketitle

\begin{abstract}
Measurements of charged and neutral kaon production provide a direct test of the approximate isospin symmetry of strong interactions. The NA61/SHINE Collaboration previously reported an excess of charged over neutral kaons in the 10\% most central Ar+Sc collisions at 75$A$~GeV/$c$~\cite{isospin_nc}. This contribution presents new preliminary results on \Ks production in the 10\% most central Ar+Sc collisions at 150$A$~GeV/$c$ (center-of-mass energy per nucleon pair $\sNN=16.8$~GeV). The neutral-kaon measurement is compared with published charged-kaon data from the same collision system and centrality class. At mid-rapidity, the preliminary charged-to-neutral kaon ratio is $R_K=(K^+ + K^-)/(2K^{0}_{\mathrm{S}})=1.209\pm0.065$, where the quoted uncertainty is total. The new result extends the \NAS observation of the charged-over-neutral kaon excess to the highest Super Proton Synchrotron (SPS) energy available for the Ar+Sc system.
\end{abstract}

\keywords{NA61/SHINE; strangeness; neutral kaons; isospin symmetry; heavy-ion collisions.}

\section{Introduction}
\label{sec:introduction}

The approximate symmetry of strong interactions under the interchange of up and down quarks implies similar production of charged and neutral kaons in nucleus--nucleus collisions. A convenient observable used to test this expectation is the charged-to-neutral kaon ratio
\begin{equation}
R_K = \frac{K^+ + K^-}{2K^0_{\mathrm{S}}},
\label{eq:rkdef}
\end{equation}
where $K^+$ and $K^-$ denote the charged-kaon yields and $K^0_{\mathrm{S}}$ is the short-lived neutral kaon. If isospin symmetry is fulfilled, one expects $R_K = 1$ for systems with equal numbers of protons and neutrons~\cite{isospin_nc,pdg}.

The \NAS Collaboration measured charged-hadron production in central $^{40}$Ar+$^{45}$Sc collisions over the SPS energy scan~\cite{arsc_charged}. In a later study, based on neutral-kaon measurements at beam momentum 75$A$~GeV/$c$, \NAS reported $R_K=1.184\pm0.061$ at mid-rapidity, thus observing that charged kaons are produced more abundantly than neutral kaons~\cite{isospin_nc}. This unexpected result motivates extending the \Ks measurements to other beam momenta.

This paper presents new preliminary results on \Ks production in the 10\% most central Ar+Sc collisions at 150$A$~GeV/$c$. The new neutral-kaon measurement is compared with the published charged-kaon spectra from the same collision system and centrality class. Preliminary results at 40$A$~GeV/$c$ and the published results at 75$A$ GeV/$c$ are also shown to illustrate the energy dependence.

\section{Experimental setup}
\label{sec:experiment}

The \NAS experiment\cite{na61facility} is located in the H2 beamline of the CERN SPS and is designed to study hadron production in hadron--hadron, hadron--nucleus, and nucleus--nucleus interactions. For the Ar+Sc energy-scan measurements, the main tracking detectors were four large-volume Time Projection Chambers, two of them placed inside superconducting magnets. The magnetic field was scaled with beam momentum in order to obtain similar acceptance at different SPS energies. The Projectile Spectator Detector was used for centrality selection.

The Ar+Sc data used here were collected in 2015 with a stack of Sc target plates. The analysis is based on the 10\% most central collisions selected offline using the Projectile Spectator Detector response. More details on the apparatus and the Ar+Sc data taking can be found in Refs.~\cite{na61facility,arsc_charged}.

\section{Analysis procedure}
\label{sec:analysis}

Neutral kaons are reconstructed through the decay $K^0_{\mathrm{S}}\rightarrow\pi^+\pi^-$ using the characteristic $V^0$ topology. The analysis follows closely the procedure used in the published 75$A$~GeV/$c$ study~\cite{isospin_nc}. Only data of good quality are retained, a well-reconstructed primary vertex is required, and additional timing and beam-quality selections are applied. Approximately $3.94\times10^5$ events remain after the full event selection.

The \Ks candidates are built from pairs of oppositely charged tracks forming a secondary vertex. Quality criteria are applied to the daughter tracks and to the $V^0$ topology, including requirements on the number of reconstructed clusters and the decay geometry. The analysis is performed in seven rapidity intervals covering $-1.5<y<2.0$ in the collision center-of-mass reference system. For most intervals the transverse momentum bin width is $\Delta p_{\mathrm{T}}=0.25$~GeV/$c$, while in the highest-rapidity interval it is $\Delta p_{\mathrm{T}}=0.20$~GeV/$c$. The upper limit of the measured \(p_{\mathrm{T}}\) range depends on rapidity and varies between 0.8 and 2.0 GeV/\(c\).

%The raw \Ks signal is extracted from the invariant-mass distributions of $\pi^+\pi^-$ pairs in each $(y,p_{\mathrm{T}})$ bin. The spectra are corrected for acceptance and reconstruction efficiency with Monte Carlo simulations. Statistical and systematic uncertainties are then assigned to the corrected yields. The systematic uncertainties are evaluated by varying the main analysis selections and the signal-extraction procedure.

The raw \Ks signal is extracted from the invariant-mass distributions of $\pi^{+}\pi^{-}$ pairs in each $(y,p_{\mathrm{T}})$ bin. Monte Carlo simulations are used to correct the raw yields for geometrical acceptance, reconstruction efficiency, analysis-selection effects, and losses related to particle decays. Particle transport, decays, and secondary interactions in the detector are simulated using the Geant4 framework~\cite{geant4}. In the present analysis, the branching ratio $BR(K^{0}_{\mathrm{S}}\rightarrow\pi^{+}\pi^{-})=0.692$~\cite{pdg} is accounted for explicitly when calculating the corrected yields. Systematic uncertainties are evaluated by varying the main event and $V^{0}$-selection criteria and the signal-extraction procedure.

\section{Results}
\label{sec:results}

\subsection{Transverse momentum spectra}

\begin{figure}[t]
\centering
\includegraphics[width=0.32\textwidth]{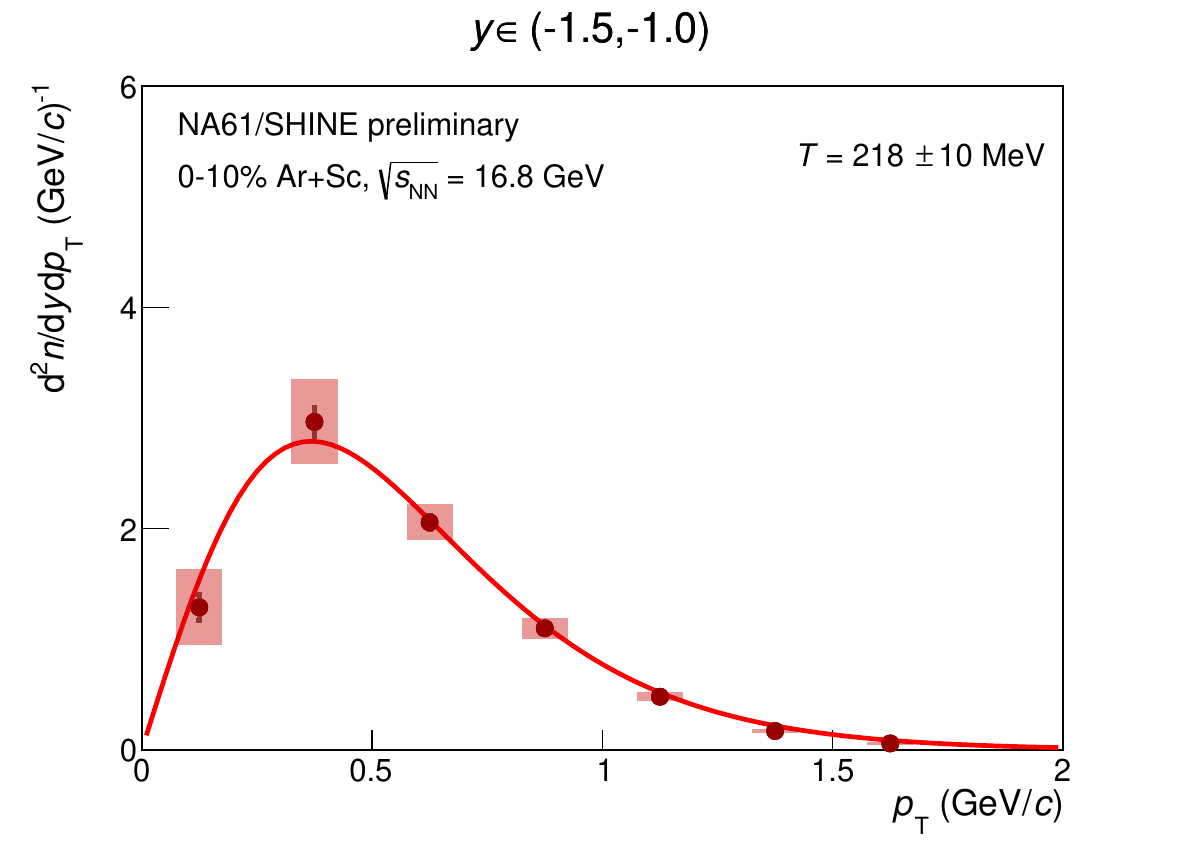}
\includegraphics[width=0.32\textwidth]{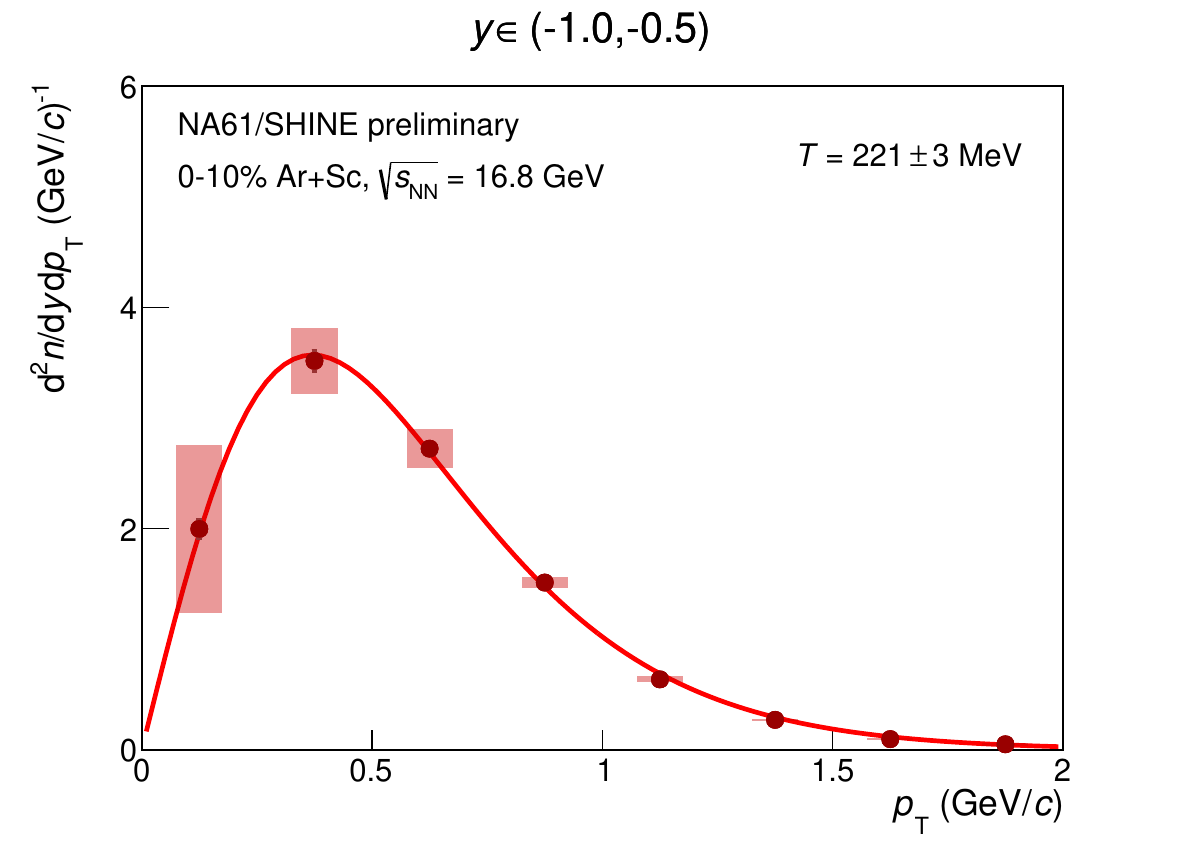}
\includegraphics[width=0.32\textwidth]{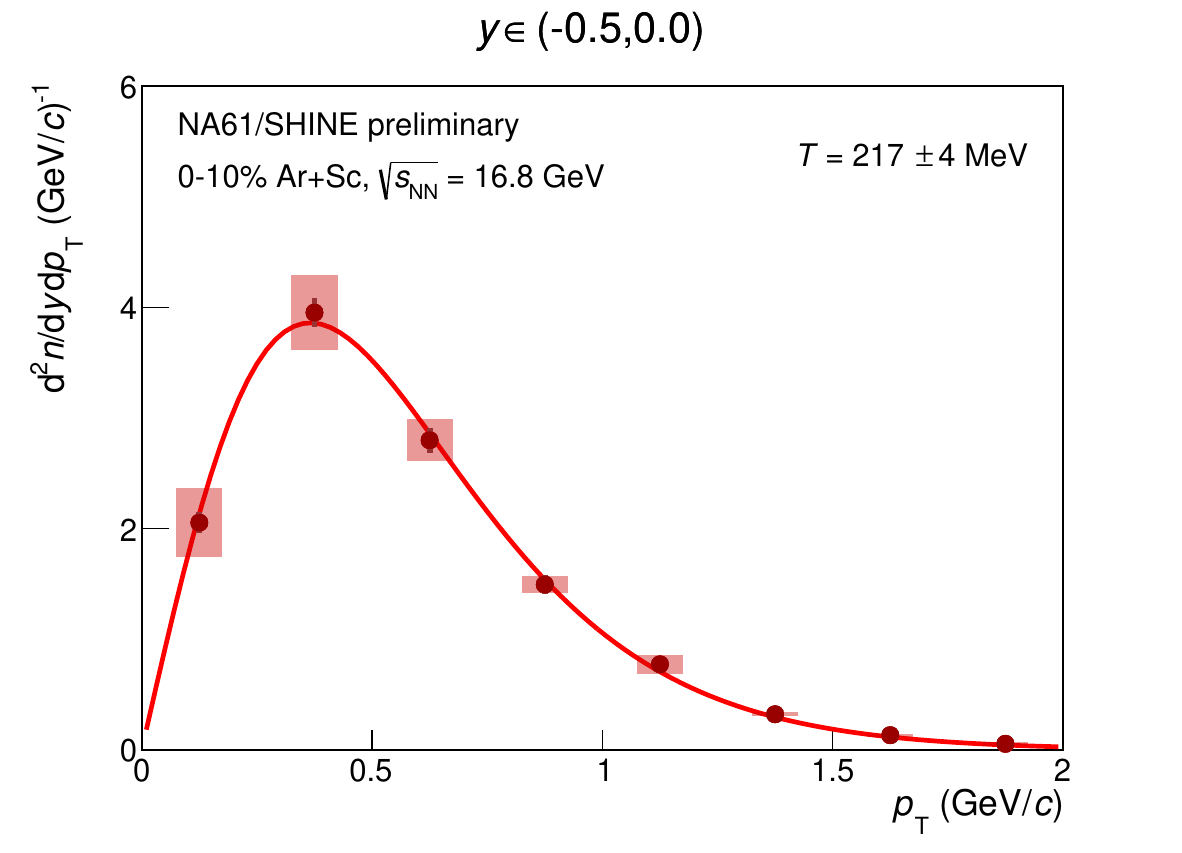}\\
\includegraphics[width=0.32\textwidth]{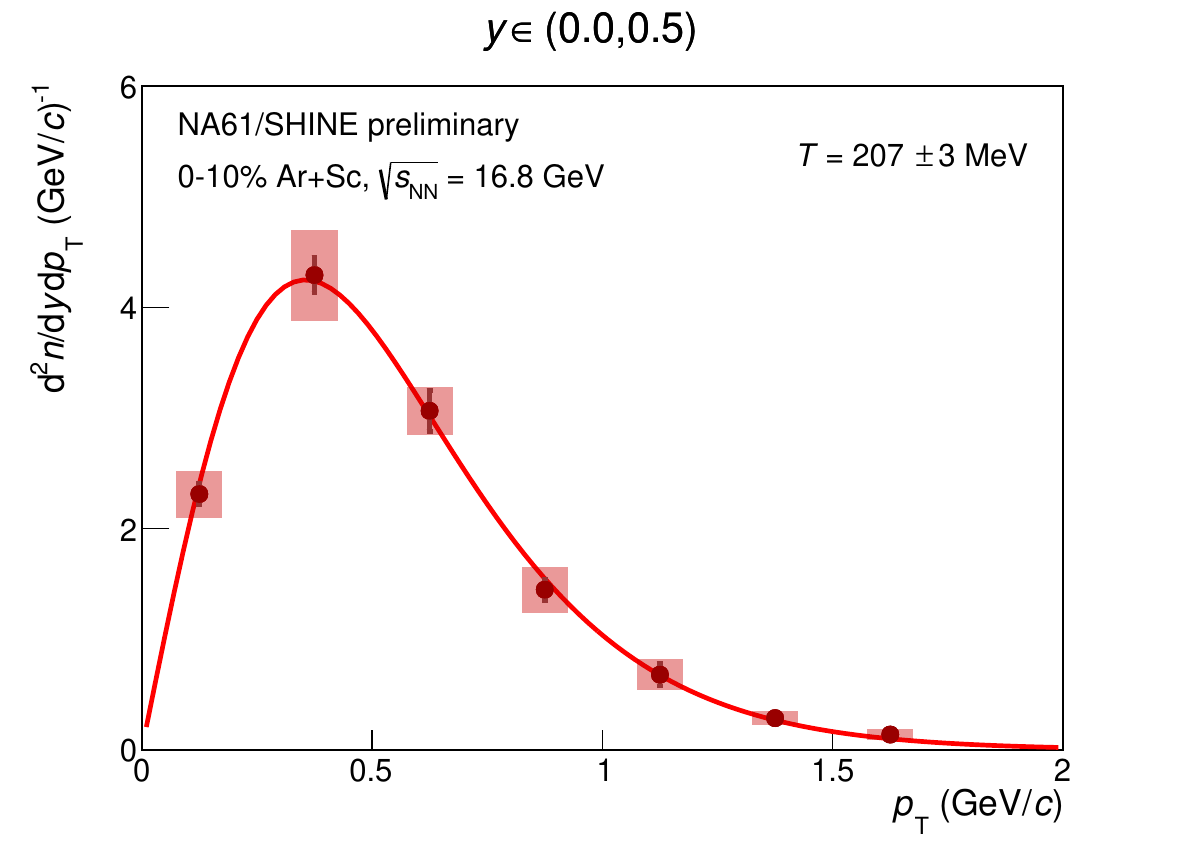}
\includegraphics[width=0.32\textwidth]{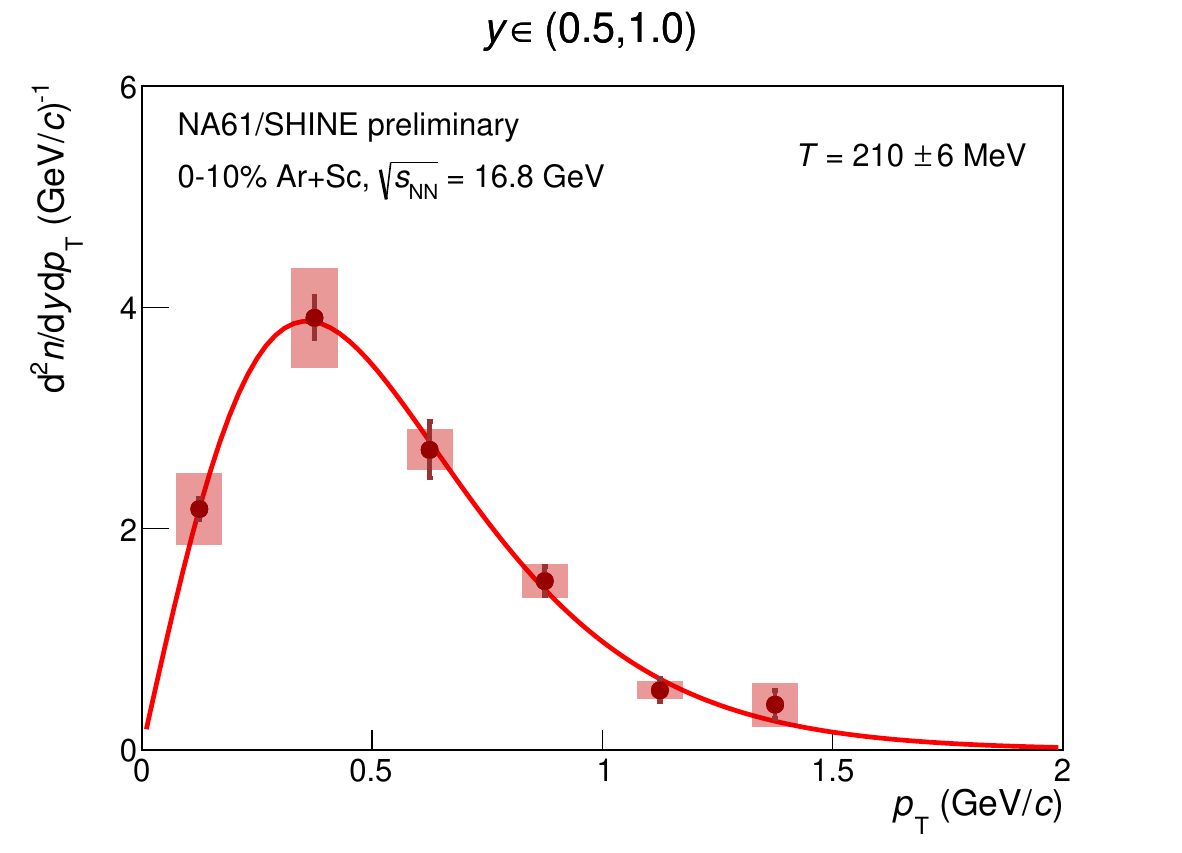}
\includegraphics[width=0.32\textwidth]{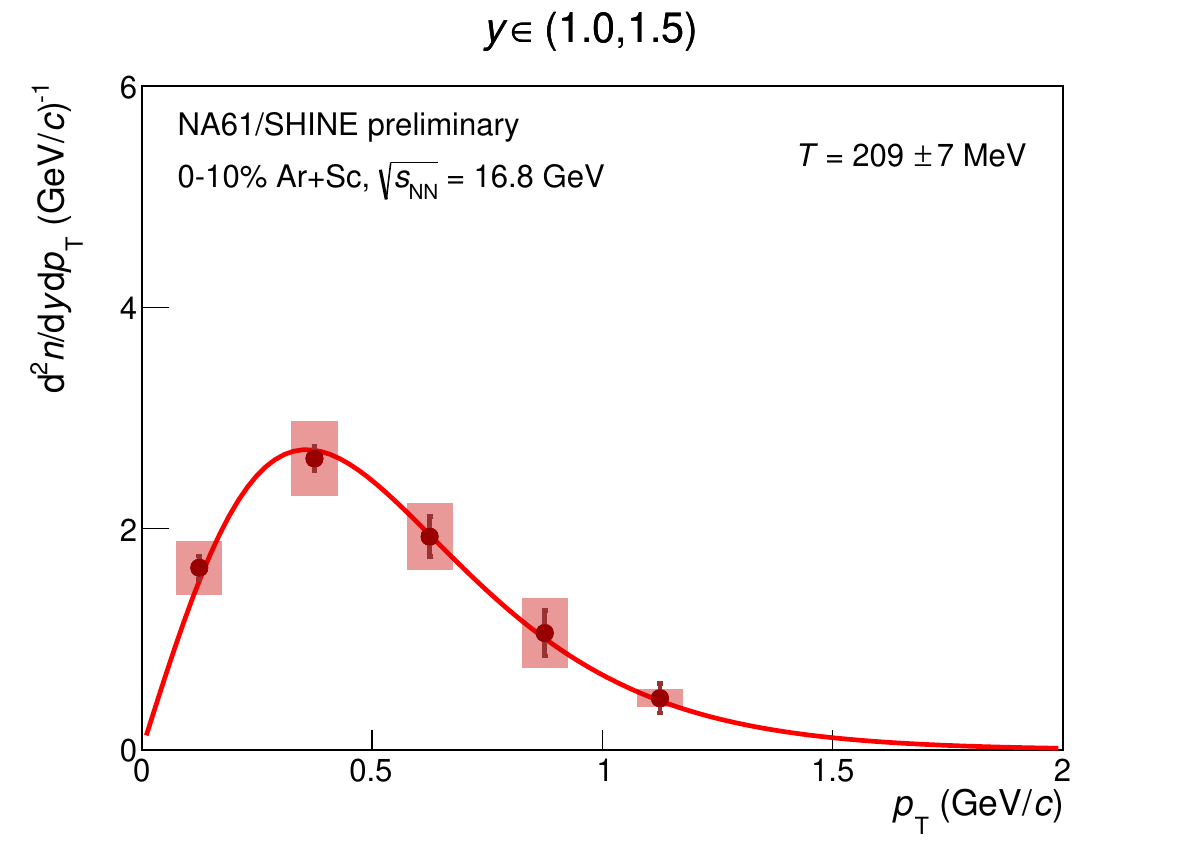}\\
\includegraphics[width=0.32\textwidth]{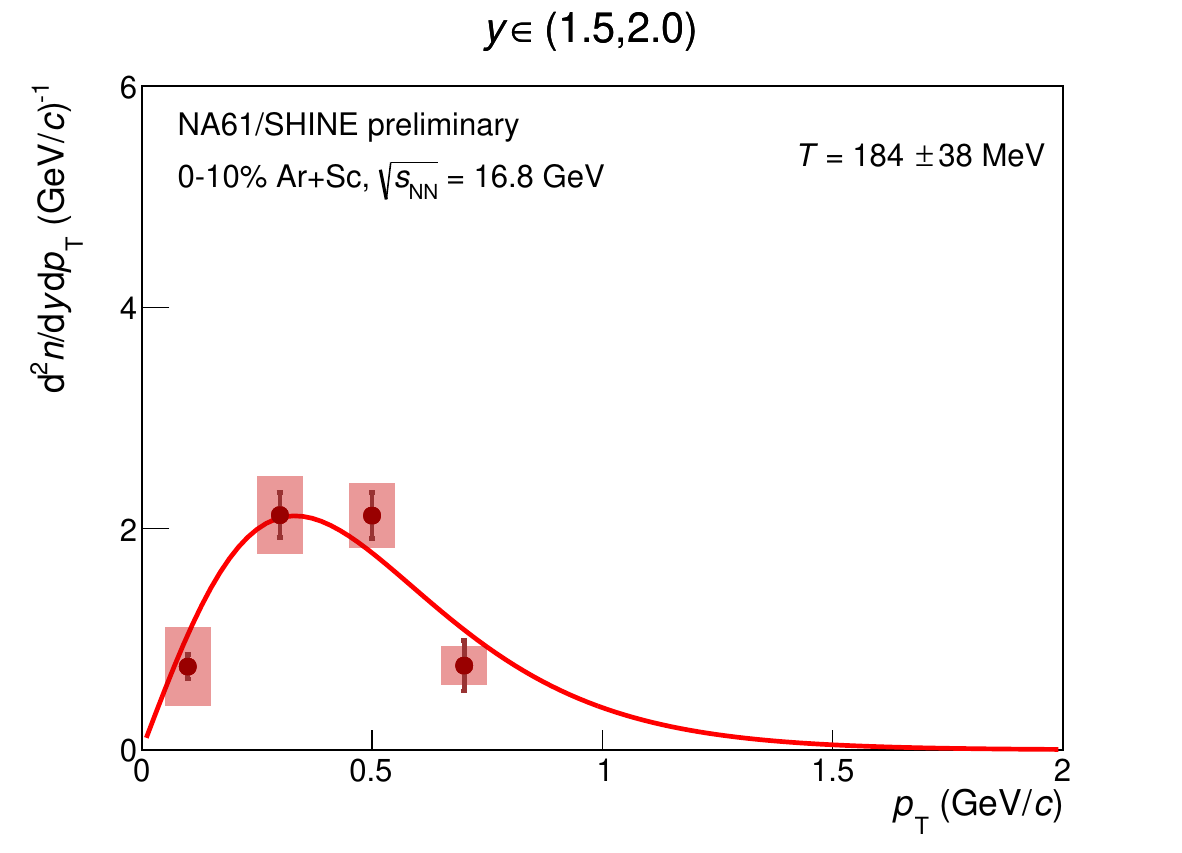}
\caption{Preliminary transverse momentum spectra of \Ks mesons in the 10\% most central Ar+Sc collisions at 150$A$~GeV/$c$ in seven rapidity intervals. Vertical bars and shaded boxes indicate statistical and systematic uncertainties, respectively.}
\label{fig:ptspectra}
\end{figure}

Figure~\ref{fig:ptspectra} shows the preliminary double-differential per event yields d$^2n/($d$y\,$d$p_{\mathrm{T}})$ of \Ks mesons in the 10\% most central Ar+Sc collisions at 150$A$~GeV/$c$. The spectra are measured in seven rapidity intervals. Vertical bars represent statistical uncertainties and shaded boxes correspond to systematic uncertainties. Smooth curves representing an exponential shape, with an inverse slope parameter $T$, are used to estimate the contribution from the unmeasured high-$p_{\mathrm{T}}$ region.

\subsection{Rapidity distribution}

The rapidity distribution obtained from the $p_{\mathrm{T}}$-integrated spectra is described with a double-Gaussian function,
\begin{equation}
f(y)=A_1\exp\left[-\frac{(y+\mu)^2}{2\sigma^2}\right]
+A_2\exp\left[-\frac{(y-\mu)^2}{2\sigma^2}\right],
\label{eq:doublegauss}
\end{equation}
where $y$ is the rapidity, $A_1$ and $A_2$ are the amplitudes of the two Gaussian components, $\mu$ determines their displacement from mid-rapidity ($y$ = 0), and $\sigma$ is their common width. The fit is used to interpolate between the measured points and to estimate the contribution from the unmeasured rapidity region.

The preliminary value of the mid-rapidity yield is
\begin{equation*}
\left.\frac{\mathrm{d}n}{\mathrm{d}y}\right|_{y=0} = 2.980\pm0.046\,\text{(stat.)}\pm0.136\,\text{(syst.)}.
\label{eq:midrapidity}
\end{equation*}
\noindent
For completeness, the corresponding preliminary mean multiplicity is $\langle K^0_{\mathrm{S}}\rangle=9.58\,\pm0.26\,\text{(stat.)}\pm0.87\,\text{(syst.)}$.

\begin{figure}[t]
    \centering
    \includegraphics[width=0.92\textwidth]{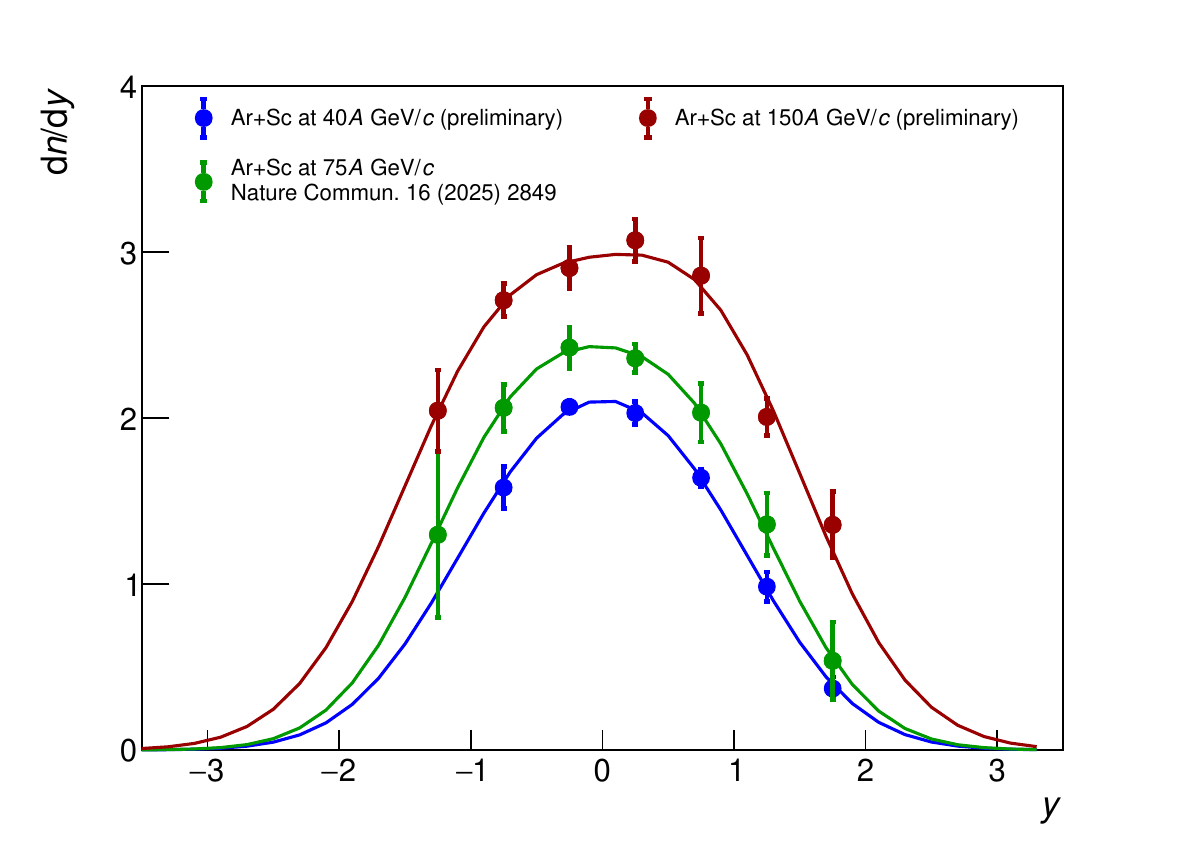}
    \caption{Rapidity distributions of \Ks mesons in the 10\% most central Ar+Sc collisions at 40$A$, 75$A$, and 150$A$~GeV/$c$. The 40$A$ and 150$A$~GeV/$c$ results are preliminary; the 75$A$~GeV/$c$ result is published in Ref.~\cite{isospin_nc}.}
    \label{fig:dndy}
\end{figure}

Figure~\ref{fig:dndy} compares the rapidity distributions measured by \NAS in central Ar+Sc collisions at 40$A$, 75$A$, and 150$A$~GeV/$c$. The 75$A$~GeV/$c$ result is published in Ref.~\cite{isospin_nc}, whereas the 40$A$ and 150$A$~GeV/$c$ results are preliminary.

\subsection{Charged and neutral kaon production}

\begin{figure}[h!]
	\centering
	\includegraphics[width=0.94\textwidth]{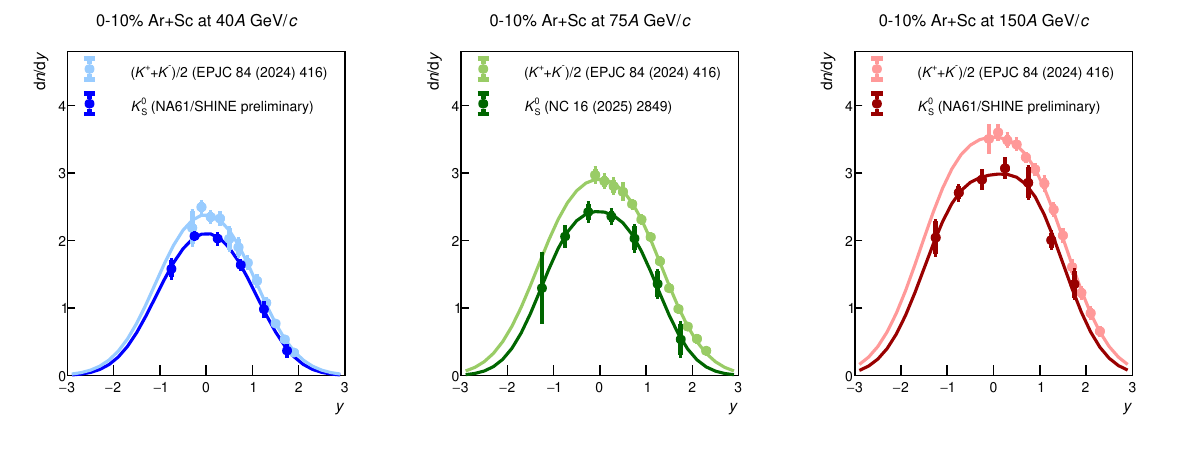}
	\caption{Comparison of the rapidity distributions of \Ks mesons and the averaged charged-kaon yield $(K^+ + K^-)/2$ in the 10\% most central Ar+Sc collisions at 40$A$ (left), 75$A$ (middle), and 150$A$~GeV/$c$ (right). The charged-kaon data are from Ref.~\cite{arsc_charged}. The neutral-kaon results at 40$A$ and 150$A$~GeV/$c$ are preliminary.}
	\label{fig:chargedneutral}
\end{figure}

The new neutral-kaon results can be compared directly with the charged-kaon spectra measured in the same collision system and centrality class~\cite{arsc_charged}. Figure~\ref{fig:chargedneutral} shows the rapidity distributions of \Ks and of the averaged charged-kaon yield $(K^+ + K^-)/2$ at 40$A$, 75$A$, and 150$A$~GeV/$c$. At all three beam momenta the charged-kaon yield is higher than the neutral-kaon yield over a broad rapidity interval.

At 150$A$~GeV/$c$, the published charged-kaon mid-rapidity yields are $4.422\pm0.013\,\text{(stat.)}\pm0.154\,\text{(syst.)}$ for $K^+$ and $2.785\pm0.010\,\text{(stat.)}\pm0.072\,\text{(syst.)}$ for $K^-$~\cite{arsc_charged}. Together with the neutral-kaon measurement from Sec.~\ref{eq:midrapidity}, this gives the preliminary value
\[
R_K = 1.209\pm0.065,
\label{eq:rk150}
\]
where the quoted uncertainty is total.

\begin{figure}[h!]
    \centering
    \includegraphics[width=0.80\textwidth]{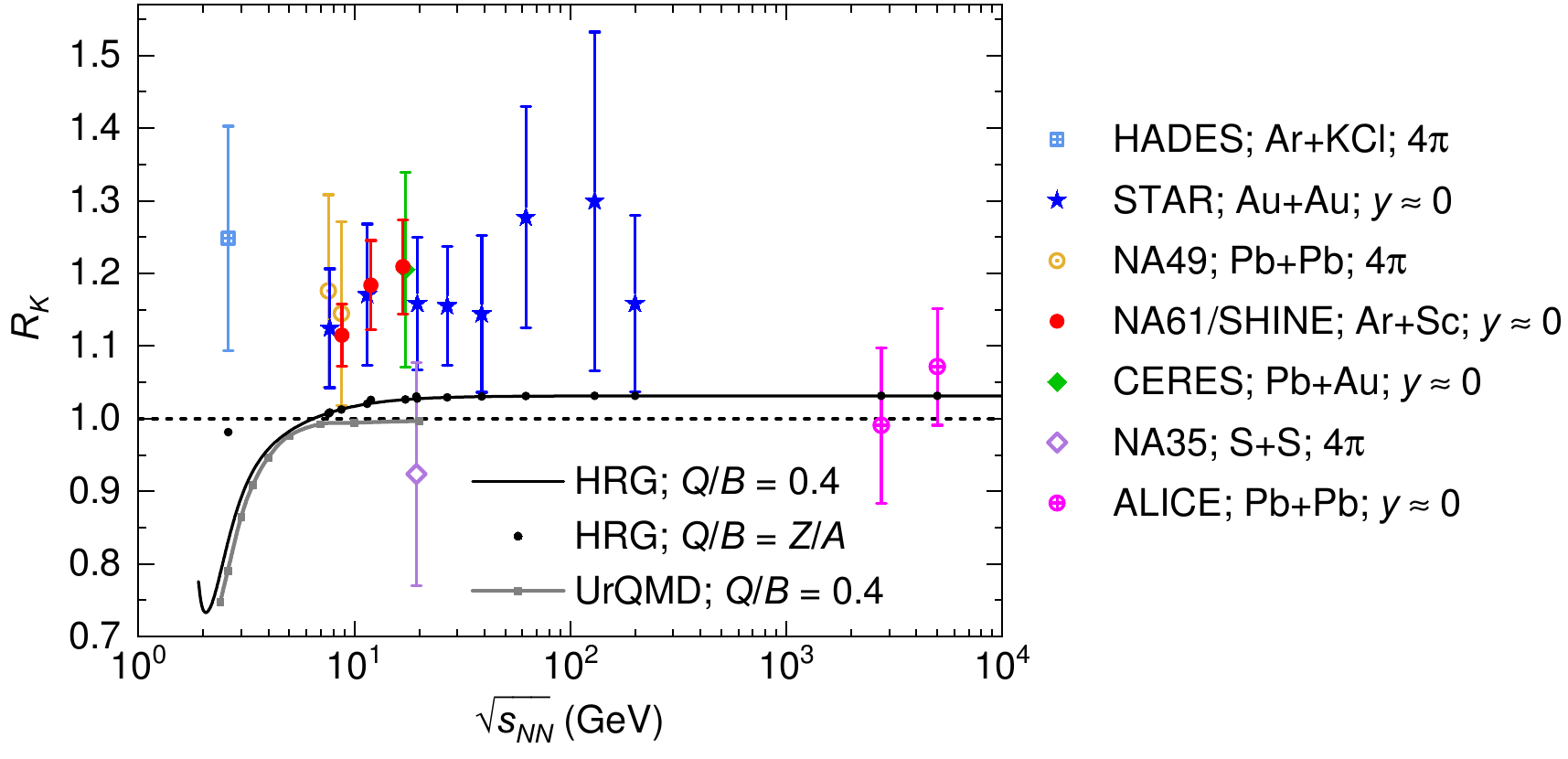}
    \caption{Charged-to-neutral kaon ratio as a function of $\sqrt{s_{\mathrm{NN}}}$ in nucleus--nucleus collisions.
    	For the \NAS Ar+Sc measurements, the 75$A$~GeV/$c$ result is published in Ref.~\cite{isospin_nc}, whereas the 40$A$ and 150$A$~GeV/$c$ results are preliminary. The world data are discussed in Ref.~\cite{isospin_nc} and the new ALICE Pb+Pb point  at $\sqrt{s_{\mathrm{NN}}}=5.02$~TeV is based on the measurements reported in Refs.~\cite{alice_prc101,alice_prc114}.}
    \label{fig:rkenergy}
\end{figure}

Figure~\ref{fig:rkenergy} summarizes the energy dependence of the charged-to-neutral kaon ratio $R_K$ in nucleus--nucleus collisions, including the \NAS results for central Ar+Sc collisions together with measurements from other experiments. The point at 75$A$~GeV/$c$ is published, whereas the 40$A$ and 150$A$~GeV/$c$ results are preliminary.

\section{Summary}
\label{sec:summary}

New preliminary results on \Ks production in the 10\% most central Ar+Sc collisions at 150$A$~GeV/$c$ were presented. The mid-rapidity yield was determined as $\left.\mathrm{d}n/\mathrm{d}y\right|_{y=0}=2.980\pm0.046\,\text{(stat.)}\pm0.136\,\text{(syst.)}$. When combined with the published charged-kaon data from the same collision system and centrality class, this gives a preliminary charged-to-neutral kaon ratio $R_K=1.209\pm0.065$.

Together with the published 75$A$~GeV/$c$ point and the preliminary 40$A$~GeV/$c$ result, the new 150$A$~GeV/$c$ measurement indicates that the charged-over-neutral kaon excess persists over a broad part of the SPS Ar+Sc energy scan. Analyses at lower beam momenta are ongoing.

\section*{Acknowledgements}
The author gratefully acknowledges the support of the Scientific Council of the Physical Sciences Discipline of Warsaw University of Technology. The results presented here were obtained within the NA61/SHINE Collaboration.

\end{document}